\pdfoutput=1
\documentclass[11pt,a4paper]{article}

\usepackage[T1]{fontenc}
\usepackage[utf8]{inputenc}
\usepackage{lmodern}
\usepackage{microtype}
\usepackage{amsmath,amssymb,amsthm,bm,mathtools}
\usepackage{graphicx}
\usepackage{booktabs}
\usepackage[skip=6pt]{caption}
\usepackage{enumitem}
\usepackage{xcolor}
\usepackage{placeins}
\usepackage[numbers,sort&compress]{natbib}
\usepackage[hidelinks]{hyperref}
\usepackage[nameinlink,noabbrev]{cleveref}
\usepackage[margin=1in]{geometry}
\numberwithin{equation}{section}
\setlist{nosep}

\title{Reservoir History Matching with a\\ Physics-Embedded Residual RNN}
\author{J. Nagoor Kani\thanks{Corresponding author. Email: \texttt{kbenasier@gmail.com}.}\\[2pt] {\normalsize Independent Researcher}}
\date{}

\begin{document}
\maketitle

\begin{abstract}
History matching estimates uncertain reservoir properties, such as permeability and porosity, from production data. Randomized maximum likelihood (RML) quantifies the uncertainty of these estimates, but it needs many reservoir simulations. We combine three components to reduce this cost for waterflooded reservoirs. A truncated Karhunen--Lo\`eve expansion represents the property fields with a few coefficients. A reduced-order model, based on proper orthogonal decomposition (POD) and the discrete empirical interpolation method (DEIM), represents the flow with a few modes and conserves the fluid volume in every gridblock. A physics-embedded deep residual recurrent neural network (DR-RNN), whose layers evaluate the residual of the reduced transport equation, advances the water saturation in time. We test the framework on two waterflooding problems and compare it with RML based on the full simulator. The first problem estimates permeability and porosity jointly, and the second estimates permeability from 3,900 days of history. A standard POD--DEIM model is unstable in both problems, whereas the DR-RNN predicts the saturation with mean errors of 14.5\% and 25\%. The reservoirs matched with the DR-RNN and with the simulator show the same main features, and their mean updates have correlations of 0.94 to 0.96. The match of the DR-RNN is less exact, and its forecast is more uncertain. The DR-RNN is about 6 and 15 times faster per ensemble member in the two problems, and about 5 times faster in the second problem when the training is counted. In the second problem, including the error of the reduced model in the inversion improves both the match and the forecast.
\end{abstract}


\section{Introduction}
\label{sec:introduction}

Decisions on the development of an oil reservoir depend on forecasts of its future production. These forecasts are made with reservoir simulators, whose predictions are only as reliable as the rock properties supplied to them. Permeability and porosity are measured directly at a few wells and are uncertain everywhere else. The production history of the wells, that is, their rates, water--oil ratios and bottomhole pressures, contains indirect information about these properties. History matching uses this information: it adjusts the reservoir model until the simulated history agrees with the measured one \cite{oliver2008,oliverchen2011}.

History matching is an ill-posed inverse problem \cite{tarantola2005,kaipio2005}. The number of unknown gridblock properties is much larger than the number of independent data, and many different reservoirs can reproduce the same history. These reservoirs may still give different forecasts. A single matched model is therefore not enough, and the uncertainty that remains after matching must be quantified. Bayesian inference provides a framework for this purpose. It combines prior geological knowledge with the likelihood of the data, and the resulting posterior distribution describes all reservoir models that are consistent with both \cite{stuart2010,oliver2008}.

Exploring the posterior distribution requires many forward simulations. Markov chain Monte Carlo (MCMC) methods are general sampling tools \cite{metropolis1953,hastings1970}, but their cost is prohibitive for most reservoir models \cite{olivercunha1997}. Ensemble smoothers \cite{emerick2013} and randomized maximum likelihood (RML) \cite{kitanidis1995,oliverhe1996} are more practical. In RML, a realization of the prior and a perturbed copy of the data define one optimization problem, and the solutions of many such problems approximate the posterior distribution. The samples are exact for linear models with Gaussian prior and errors, and approximate otherwise \cite{oliver2017,ba2022}. RML has been applied to reservoir problems of realistic size \cite{gao2006}, but every optimization still needs repeated simulations and gradients.

Surrogate models can lower this cost. Polynomial-chaos expansions have been used for the Bayesian inversion of subsurface models \cite{elsheikh2014,khatoon2021}, and deep convolutional and recurrent networks have been combined with RML \cite{tang2020}. These surrogates learn the relation between the inputs and the outputs of the simulator from data. Reduced-order models follow a different route: they keep the discretized flow equations but solve them in a low-dimensional subspace. The subspace is usually obtained by proper orthogonal decomposition (POD) \cite{sirovich1987,benner2015,cardoso2009}, and the discrete empirical interpolation method (DEIM) evaluates the nonlinear terms at a few gridblocks only \cite{barrault2004,chaturantabut2010}. Both techniques have been applied to flow in porous media \cite{chaturantabut2011,ghasemi2016}. For history matching, POD has been combined with linearized reduced models \cite{kaleta2011,xiao2019}.

A reduced model of a waterflood is difficult to build for two reasons. First, the water front is sharp and moves through the reservoir, so a small number of modes cannot represent it exactly, and the errors of the reduced equations can grow with time. Second, the front is carried by the total fluid flux. If this flux is computed from an approximate pressure, fluid is not conserved in the individual gridblocks, and the computed saturation can leave its physical range. The first difficulty motivated the use of the deep residual recurrent neural network (DR-RNN), which was introduced for model reduction by Nagoor Kani and Elsheikh \cite{nagoor2017} and later applied to uncertainty quantification of two-phase flow \cite{nagoor2019}. The layers of the DR-RNN correspond to successive residual-reduction steps of the discretized equations. We call the network physics-embedded, because each layer evaluates the discretized flow equation. In physics-informed neural networks, in contrast, the governing equations enter through the training loss \cite{raissi2019}. The DR-RNN therefore keeps the structure of the physical model, and its training can compensate part of the reduction error. The second difficulty can be avoided by reducing the flux itself instead of the pressure \cite{ghasemi2015}.

In a previous study \cite{nagoor2026}, we combined the DR-RNN with a Karhunen--Lo\`eve (K--L) expansion and RML to solve inverse heat conduction problems. That study introduced the initialization of the first layer with the Newton matrix. It estimated a time-dependent boundary heat flux, a time-dependent heat-transfer coefficient and a spatially varying diffusivity, all in one space dimension. The estimates reproduced the main features of the reference profiles, but the error of the surrogate was not quantified. A waterflood is a harder test for this approach. The solution contains a moving front, the flux and the saturation are coupled, and the number of gridblocks is much larger, so the flow equations must first be reduced to a few modes. The error of this reduction must then be considered in the inversion.

The contribution of this study is to extend this approach to the history matching of waterflooded reservoirs. The proposed reduced model has three parts. A K--L expansion reduces the number of unknown reservoir properties. A volume-conserving POD model computes the total flux from a small linear system. A DR-RNN, with a Newton-initialized first layer, advances the saturation with the POD--DEIM transport equation. In addition, the error of the reduced model is estimated and included in the likelihood. To our knowledge, the DR-RNN has so far been used for reservoir flow only in forward uncertainty quantification, and not in history matching.

We test the framework on two waterflooding problems. The first is a small two-dimensional reservoir with unknown permeability and porosity, for which RML with the full-order simulator is affordable and provides a reference. The second is a larger two-dimensional reservoir with a long production history.

The paper is organized as follows. Section~\ref{sec:problem_setup} gives the Bayesian formulation and the flow equations. Section~\ref{sec:methodology} describes the K--L parameterization, the RML procedure, the reduced-order model and the DR-RNN. Section~\ref{sec:results} presents the two test problems. Section~\ref{sec:conclusions} gives the conclusions.

\section{Problem Set-Up}
\label{sec:problem_setup}

\subsection{Bayesian Formulation}
\label{subsec:bayes}

Let the unknown gridblock properties be collected in an $N_m$-dimensional vector $\bm{m}$. In this work, $\bm{m}$ contains the logarithm of permeability and, in the first test problem, also the porosity. The reservoir simulator is denoted by $g_h$. For a given $\bm{m}$, it predicts the $N_d$ well responses recorded during the history period,
\begin{equation}
    \bm{d}_h=g_h(\bm{m}).
    \label{eq:predicted_data}
\end{equation}
The observed data contain a measurement error $\bm{\xi}$ that is Gaussian with zero mean and covariance matrix $\bm{C}_D$,
\begin{equation}
    \bm{d}_{h,\mathrm{obs}}=g_h(\bm{m}_{\mathrm{true}})+\bm{\xi},
    \qquad \bm{\xi}\sim\mathcal{N}(\bm{0},\bm{C}_D).
    \label{eq:observed_data}
\end{equation}
The errors are independent, so $\bm{C}_D$ is diagonal. Its entries differ between pressures and rates, which have different units and accuracies.

The prior knowledge of the geology is described by a Gaussian density $f(\bm{m})$ with mean $\bm{m}_{\mathrm{pr}}$ and covariance matrix $\bm{C}_M$. Bayes' theorem combines it with the likelihood of the data into the posterior density
\begin{equation}
\begin{aligned}
    \pi(\bm{m})
    &\propto f(\bm{d}_{h,\mathrm{obs}}\mid\bm{m})\,f(\bm{m})\\
    &\propto\exp\Bigl[
    -\tfrac12(\bm{m}-\bm{m}_{\mathrm{pr}})^T\bm{C}_M^{-1}(\bm{m}-\bm{m}_{\mathrm{pr}})
    -\tfrac12\bigl(g_h(\bm{m})-\bm{d}_{h,\mathrm{obs}}\bigr)^T\bm{C}_D^{-1}
    \bigl(g_h(\bm{m})-\bm{d}_{h,\mathrm{obs}}\bigr)\Bigr].
\end{aligned}
    \label{eq:bayes_posterior}
\end{equation}
The first term keeps the reservoir close to the prior geology, and the second term measures the mismatch with the production data. We sample this density with the RML procedure of Section~\ref{subsec:rml}.

\subsection{Governing Equations of Waterflooding}
\label{subsec:governing}

We consider the immiscible flow of oil ($o$) and water ($w$) in a reservoir with closed outer boundaries. Capillary pressure and compressibility are neglected. The balance of each phase $i=o,w$ is \cite{chen2006}
\begin{equation}
    \phi\frac{\partial S_i}{\partial t}+\nabla\cdot\bm{v}_i=q_i,
    \qquad
    \bm{v}_i=-\bm{K}\lambda_i\left(\nabla p-\rho_i g\nabla z\right),
    \qquad
    S_o+S_w=1,
    \label{eq:phase_balance}
\end{equation}
where $\phi$ is the porosity, $S_i$ the saturation, $\bm{v}_i$ the Darcy velocity, $q_i$ the source term of the wells, $\bm{K}$ the permeability, $p$ the pressure, $\rho_i$ the density, $g$ the gravitational acceleration and $z$ the depth. The phase mobility is $\lambda_i=k_{ri}(S_w)/\mu_i$, where $\mu_i$ is the viscosity. The relative permeabilities follow the Brooks--Corey form \cite{brooks1964},
\begin{equation}
    k_{rw}=k_{rw}^0\,S_{wn}^{N_w},
    \qquad
    k_{ro}=k_{ro}^0\,(1-S_{wn})^{N_o},
    \qquad
    S_{wn}=\frac{S_w-S_{wir}}{1-S_{wir}-S_{or}},
    \label{eq:relperm}
\end{equation}
with $S_{wn}$ limited to $[0,1]$. Here, $S_{wir}$ and $S_{or}$ are the irreducible water and residual oil saturations, $k_{ri}^0$ are the endpoint values, and $N_i$ are the Corey exponents.

It is convenient to rewrite the two phase balances as one equation for the total flow and one for the water. With the total velocity $\bm{v}_t=\bm{v}_o+\bm{v}_w$, the total mobility $\lambda_t=\lambda_o+\lambda_w$ and the water fractional flow $f_w=\lambda_w/\lambda_t$, they become
\begin{align}
    \nabla\cdot\bm{v}_t&=q_o+q_w,
    \qquad
    \bm{v}_t=-\bm{K}\left[\lambda_t\nabla p-(\lambda_w\rho_w+\lambda_o\rho_o)g\nabla z\right],
    \label{eq:flow}\\
    \phi\frac{\partial S_w}{\partial t}
    &+\nabla\cdot\left[f_w\bm{v}_t
    +\bm{K}\frac{\lambda_w\lambda_o}{\lambda_t}(\rho_w-\rho_o)g\nabla z\right]=q_w.
    \label{eq:transport}
\end{align}
The \emph{flow equation}~\eqref{eq:flow} is linear for a given saturation. It determines the pressure and the total velocity. The \emph{transport equation}~\eqref{eq:transport} is nonlinear. It describes how the total velocity carries the water front through the reservoir. The reduced model of Section~\ref{subsec:rom} treats these two equations differently for this reason.

\subsection{Full-Order Simulator}
\label{subsec:fom}

The equations are discretized with the finite-volume method on $N$ gridblocks. In each time step, the flow equation is solved first with the mobilities of the previous step, and the transport equation is solved next with the implicit Euler method. Let $\bm{p}$ and $\bm{S}$ be the vectors of gridblock pressures and water saturations. The vector $\bm{q}$ contains the total flow rates through all interior faces and all well completions.

Darcy's law gives the rate $q_f$ through a face $f$ between gridblocks $i$ and $j$ as
\begin{equation}
    \frac{q_f}{\tau_f}=p_i - p_j + h_f,
    \label{eq:face_rate}
\end{equation}
where $\tau_f$ is the product of the transmissibility and the total mobility of the upstream gridblock, and $h_f$ is the gravity term, which is zero for a horizontal reservoir. The well completions satisfy an analogous relation with the well index of Peaceman and the bottomhole pressure (BHP). The incompressible volume balance requires that the inflow of each gridblock equals its outflow,
\begin{equation}
    \bm{B}\bm{q}_{t+1}=\bm{s},
    \label{eq:volume_balance}
\end{equation}
where $\bm{B}$ sums the rates of each gridblock and the completion rates of each rate-controlled well, and $\bm{s}$ contains the prescribed well rates. Equations~\eqref{eq:face_rate} and~\eqref{eq:volume_balance} give a linear system for the pressure,
\begin{equation}
    \bm{A}_p\,\bm{p}_{t+1}=\bm{b}_p.
    \label{eq:pressure_system}
\end{equation}
The water saturation then follows from
\begin{equation}
    \bm{M}\left(\bm{S}_{t+1}-\bm{S}_t\right)
    +\Delta t\,\bm{F}(\bm{S}_{t+1},\bm{q}_{t+1})=\bm{0},
    \label{eq:sat_system}
\end{equation}
where $\bm{M}$ is the diagonal matrix of the pore volumes, and $\bm{F}$ is the net water outflow of the gridblocks, including the wells. The nonlinear system~\eqref{eq:sat_system} is solved with Newton's method. This solver is called the full-order model (FOM). It generates the training data, the synthetic observations and the reference solutions.

\section{Methodology}
\label{sec:methodology}

The proposed framework has four parts. First, a K--L expansion reduces the property fields to a small vector of coefficients (Section~\ref{subsec:kl}). Second, RML turns the Bayesian inference for these coefficients into a set of optimization problems (Section~\ref{subsec:rml}). Third, a reduced-order model represents the fluid flux and the saturation with a few modes (Section~\ref{subsec:rom}). Fourth, a DR-RNN advances the reduced saturation in time (Section~\ref{subsec:drrnn}). Section~\ref{subsec:workflow} summarizes the complete procedure.

\subsection{Karhunen--Lo\`eve Expansion of the Reservoir Properties}
\label{subsec:kl}

The reservoir properties have one value in every gridblock, but neighbouring values are strongly correlated. The discrete K--L expansion uses this correlation to represent the fields with fewer unknowns \cite{ghanem1991,reynolds1996}. It is obtained from the singular value decomposition (SVD) of the prior covariance matrix,
\begin{equation}
    \bm{C}_M=\bm{\Psi}\bm{\Lambda}\bm{\Psi}^T,
    \label{eq:kl_svd}
\end{equation}
where the columns $\bm{\psi}_k$ of $\bm{\Psi}$ are the modes, and $\bm{\Lambda}$ contains the variances $\lambda_1\geq\lambda_2\geq\ldots\geq0$. If $\bm{m}$ contains properties with different units, each property is first divided by its prior standard deviation.

We keep the first $n$ modes, so that a property field is written as
\begin{equation}
    \bm{m}(\bm{c})=\bm{m}_{\mathrm{pr}}
    +\sum_{k=1}^{n}\sqrt{\lambda_k}\,\bm{\psi}_k c_k+\bm{m}^{\perp},
    \qquad c_k\sim\mathcal{N}(0,1).
    \label{eq:kl_truncated}
\end{equation}
The inversion estimates only the coefficient vector $\bm{c}=[c_1,\ldots,c_n]^T$. The vector $\bm{m}^{\perp}$ collects the modes that are not retained. If it were neglected, the fields would be too smooth and the uncertainty would be underestimated. We therefore draw $\bm{m}^{\perp}$ from the prior once for every ensemble member and keep it fixed during the inversion. The approximation is that the data cannot change this part of the field.

\subsection{Randomized Maximum Likelihood}
\label{subsec:rml}

RML generates approximate posterior samples by optimization \cite{kitanidis1995,oliverhe1996,oliver2008}. For each ensemble member $\ell=1,\ldots,N_e$, we draw a prior coefficient vector and perturb the data,
\begin{equation}
    \bm{c}_{\mathrm{uc},\ell}\sim\mathcal{N}(\bm{0},\bm{I}),
    \qquad
    \bm{d}_{h,\mathrm{uc},\ell}=\bm{d}_{h,\mathrm{obs}}+\bm{\xi}_\ell,
    \qquad
    \bm{\xi}_\ell\sim\mathcal{N}(\bm{0},\bm{C}_D).
    \label{eq:rml_draws}
\end{equation}
The coefficients of the history-matched reservoir are the solution of
\begin{equation}
\begin{aligned}
    \bm{c}_\ell^{*}=\underset{\bm{c}}{\operatorname{arg\,min}}\;
    \Bigl\{&\tfrac12\left(\bm{c}-\bm{c}_{\mathrm{uc},\ell}\right)^T\left(\bm{c}-\bm{c}_{\mathrm{uc},\ell}\right)\\
    &+\tfrac12\left[g_h(\bm{m}(\bm{c}))-\bm{d}_{h,\mathrm{uc},\ell}\right]^T\bm{C}_D^{-1}
    \left[g_h(\bm{m}(\bm{c}))-\bm{d}_{h,\mathrm{uc},\ell}\right]\Bigr\}.
\end{aligned}
    \label{eq:rml_objective}
\end{equation}
The first term penalizes the distance from the prior realization, and the second term penalizes the mismatch with the perturbed data. Each problem is solved with the limited-memory BFGS (L-BFGS) method \cite{liu1989}. It needs only the gradient of the objective function, and not the sensitivity of every observation, and the cost of the gradient is only a small multiple of the cost of one simulation. For linear models with Gaussian prior and errors, the solutions are exact posterior samples; for nonlinear reservoir models, they are approximate \cite{oliver2017,ba2022}. A member is accepted if its minimum objective value does not exceed $N_d+5\sqrt{2N_d}$, which is five standard deviations above the value expected for a linear problem.

\textbf{Error of the surrogate.} In the proposed framework, the simulator $g_h$ in \cref{eq:rml_objective} is replaced by the reduced model $\widehat{g}_h$, which is described in Sections~\ref{subsec:rom} and~\ref{subsec:drrnn}. The reduced model is not exact, and the inversion must not fit its error. We estimate the mean $\bm{\mu}_T$ and the covariance matrix $\bm{C}_T$ of the difference $g_h-\widehat{g}_h$ from simulations of reservoirs that are not used for training. The number of these simulations is smaller than $N_d$, so we keep only the correlations in time between the data of the same type and the same well, and reduce them by 30\%. The data are then shifted by $-\bm{\mu}_T$, and $\bm{C}_D$ is replaced by $\bm{C}_D+\bm{C}_T$ in \cref{eq:rml_draws,eq:rml_objective} \cite{kaipio2007}. A large surrogate error thus reduces the weight of the data and widens the uncertainty of the result.

\subsection{Reduced-Order Model of the Waterflood}
\label{subsec:rom}

The FOM solves two systems with $N$ unknowns in every time step. The reduced model replaces them with two small systems, one for the flux and one for the saturation.

\subsubsection{Flow Step: Reduced Total Flux}
\label{subsubsec:flux}

The transport equation does not need the pressure itself. It needs the total rates $\bm{q}$ through the faces, because they carry the water. In most POD models of reservoir flow, the pressure is reduced and the rates are computed from the approximate pressure. The volume balance~\eqref{eq:volume_balance} is then violated in the individual gridblocks: more fluid enters a gridblock than leaves it, or the reverse. This artificial source accumulates over the time steps and can push the saturation above its physical limit.

We avoid this problem by reducing the rates directly. The FOM is run for a set of training reservoirs, and the computed rate vectors are collected as snapshots. Let $\bar{\bm{q}}$ be their mean, and let the columns of $\bm{P}_q$ be the first $r_q$ left singular vectors of the centred snapshots. The rates are approximated by
\begin{equation}
    \widehat{\bm{q}}_{t+1}=\bar{\bm{q}}+\bm{P}_q\bm{a}_{t+1}.
    \label{eq:flux_pod}
\end{equation}
Every snapshot satisfies the volume balance~\eqref{eq:volume_balance} for the same well rates $\bm{s}$. The mean therefore satisfies it as well, and the modes, which are combinations of differences between snapshots, satisfy $\bm{B}\bm{P}_q=\bm{0}$. It follows that
\begin{equation}
    \bm{B}\widehat{\bm{q}}_{t+1}=\bm{s}\qquad\text{for any }\bm{a}_{t+1}.
    \label{eq:flux_conservation}
\end{equation}
In words, each mode is a circulation pattern that enters and leaves every gridblock in equal amounts. Fluid is conserved in every gridblock, no matter how few modes are used. Reduced velocity fields with this property have been used before in multiscale simulation \cite{ghasemi2015}.

The coefficients $\bm{a}_{t+1}$ are found from Darcy's law. In matrix form, \cref{eq:face_rate} reads $\bm{T}^{-1}\bm{q}=\bm{B}^T\bm{p}+\bm{h}$, where $\bm{T}$ is the diagonal matrix of the coefficients $\tau$, $\bm{h}$ contains the gravity terms and the prescribed BHPs, and $\bm{p}$ contains the gridblock pressures and the unknown BHPs with the appropriate signs. Multiplication by $\bm{P}_q^T$ eliminates the pressure, because $\bm{P}_q^T\bm{B}^T=\bm{0}$. The result is the small linear system
\begin{equation}
    \left(\bm{P}_q^T\bm{T}^{-1}\bm{P}_q\right)\bm{a}_{t+1}
    =\bm{P}_q^T\left(\bm{h}-\bm{T}^{-1}\bar{\bm{q}}\right).
    \label{eq:flux_system}
\end{equation}
Its matrix has the size $r_q\times r_q$ and is symmetric and positive definite, since all entries of $\bm{T}$ are positive. The system is solved directly by Cholesky factorization. No neural network is needed for this step, because the problem is linear and a direct solution is cheap and exact.

\textbf{Sampled faces for larger grids.} The system~\eqref{eq:flux_system} has only $r_q$ unknowns, but setting it up is not cheap. Let $\bm{\pi}_f^T$ be the row of $\bm{P}_q$ that belongs to face $f$. The matrix and the right-hand side are then sums with one term for every face and every well completion of the grid,
\begin{equation}
    \bm{P}_q^T\bm{T}^{-1}\bm{P}_q=\sum_{f}\frac{1}{\tau_f}\,\bm{\pi}_f\bm{\pi}_f^T,
    \qquad
    \bm{P}_q^T\left(\bm{h}-\bm{T}^{-1}\bar{\bm{q}}\right)=\sum_{f}\left(h_f-\frac{\bar{q}_f}{\tau_f}\right)\bm{\pi}_f.
    \label{eq:full_sums}
\end{equation}
The coefficients $\tau_f$ depend on the saturation, so both sums must be computed again in every time step. On a large grid, this takes much more time than the solution of the small system itself.

The sums can be shortened in the same way as an integral is approximated by a quadrature rule, that is, by a weighted sum over a few points. We evaluate only a small set $\mathcal{F}$ of faces and multiply the term of each face by a fixed weight $w_f\geq0$,
\begin{equation}
    \sum_{f}(\,\cdot\,)_f\;\approx\;\sum_{f\in\mathcal{F}}w_f\,(\,\cdot\,)_f .
    \label{eq:sampled_sums}
\end{equation}
Each sampled face thus also represents faces that are left out. The set $\mathcal{F}$ and the weights are determined only once, before the time stepping, with the energy-conserving sampling and weighting method \cite{farhat2015}. This method compares the full and the weighted sums for saved time steps of the training simulations. It adds faces to $\mathcal{F}$ and fits their weights by non-negative least squares until the two sums agree within a given tolerance. The well completions are always kept, with a weight of one.

The sampling does not affect the conservation of fluid. It changes only the coefficients $\bm{a}_{t+1}$, and \cref{eq:flux_conservation} holds for any coefficients. The matrix also remains symmetric, and it cannot have negative eigenvalues because the weights are not negative. We use the sampled faces only in the second test problem, where 630 of the 7,080 faces are sufficient for a tolerance of 5\%. The first test problem is small and uses all faces.

\textbf{Recovery of the bottomhole pressure.} The pressure is needed only when the BHP of a rate-controlled well is an observation. In that case, it is approximated with a separate POD basis, $\widehat{\bm{p}}=\bar{\bm{p}}+\bm{P}_p\bm{a}_p$, and the coefficients follow from the projected pressure system $(\bm{P}_p^T\bm{A}_p\bm{P}_p)\bm{a}_p=\bm{P}_p^T(\bm{b}_p-\bm{A}_p\bar{\bm{p}})$, which is also solved directly. The BHP is then computed with the well model. This pressure is used for output only, so its error does not affect the saturation.

\subsubsection{Transport Step: Reduced Saturation}
\label{subsubsec:saturation}

The saturation is approximated in the same way with its own basis. With the mean $\bar{\bm{S}}$ of the saturation snapshots and their first $r_s$ left singular vectors in $\bm{P}_s$,
\begin{equation}
    \widehat{\bm{S}}_t=\bar{\bm{S}}+\bm{P}_s\bm{y}_t,
    \qquad \bm{y}_t\in\mathbb{R}^{r_s}.
    \label{eq:sat_pod}
\end{equation}
Inserting this approximation into \cref{eq:sat_system} and projecting the result on $\bm{P}_s$ gives a system of $r_s$ nonlinear equations for $\bm{y}_{t+1}$. The evaluation of the water outflow $\bm{F}$, however, still requires all $N$ gridblocks. DEIM removes this dependence \cite{chaturantabut2010}. The vector $\bm{F}$ is approximated with $d_s$ modes, stored in $\bm{V}$, and their coefficients are determined from the entries of $\bm{F}$ in $d_s$ selected gridblocks. If $\bm{Q}$ is the matrix that selects these gridblocks, the reduced transport equation is
\begin{equation}
    \bm{y}_{t+1}-\bm{y}_t+\Delta t\,\bm{f}(\bm{y}_{t+1},\widehat{\bm{q}}_{t+1})=\bm{0},
    \qquad
    \bm{f}=\left(\bm{P}_s^T\bm{M}\bm{P}_s\right)^{-1}\bm{P}_s^T\bm{V}
    \left(\bm{Q}^T\bm{V}\right)^{-1}\bm{Q}^T\bm{F}.
    \label{eq:reduced_transport}
\end{equation}
The matrices in front of $\bm{Q}^T\bm{F}$ are computed once for each reservoir. During the time steps, only the entries of $\bm{F}$ in the selected gridblocks are evaluated. They depend on the saturations of these gridblocks and their neighbours, and on the rates through their faces, which are obtained from a few rows of $\bm{P}_s$ and $\bm{P}_q$. The vector $\bm{f}$ is the rate of change of the reduced saturation multiplied by $-1$.

\subsection{DR-RNN for the Saturation Update}
\label{subsec:drrnn}

The nonlinear system~\eqref{eq:reduced_transport} is usually solved with Newton's method. This approach has two disadvantages. It needs a Jacobian and a linear solution in every iteration. More importantly, it solves the reduced equation accurately, but the reduced equation itself contains the errors of POD and DEIM, which can accumulate over many time steps. We therefore replace Newton's method with the physics-embedded DR-RNN \cite{nagoor2017,nagoor2019}, with the Newton-initialized first layer of \cite{nagoor2026}. This section describes the residual, the layers, the initialization and the training.

\textbf{Residual.} The network is built from the residual of the implicit Euler step in \cref{eq:reduced_transport},
\begin{equation}
    \bm{r}_{t+1}=\bm{y}_{t+1}-\bm{y}_t
    +\Delta t\,\bm{f}(\bm{y}_{t+1},\widehat{\bm{q}}_{t+1}).
    \label{eq:dr_residual}
\end{equation}

The network of \cite{nagoor2026} also contains two optional corrections of the residual for large time steps. They are not needed here, because the reduced model uses the time step of the FOM.

\textbf{Layers.} The DR-RNN replaces the nonlinear iterations by a fixed sequence of $K$ residual-based updates. Let $\bm{y}_{t+1}^{(0)}=\bm{y}_t$. At layer $k$, the residual $\bm{r}_{t+1}^{(k)}$ is computed by inserting $\bm{y}_{t+1}^{(k-1)}$ into \cref{eq:dr_residual}, and the state is updated as
\begin{equation}
\bm{y}_{t+1}^{(k)}=
\begin{cases}
\bm{y}_{t+1}^{(k-1)}-\bm{w}\circ\phi_h\!\left(\bm{U}\bm{r}_{t+1}^{(k)}\right), & k=1,\\[8pt]
\bm{y}_{t+1}^{(k-1)}-\displaystyle\frac{\eta_k}{\sqrt{G_k+\epsilon}}\,\bm{r}_{t+1}^{(k)}, & k>1,
\end{cases}
\label{eq:dr_layers}
\end{equation}
where $\bm{U}$, $\bm{w}$ and $\eta_k$ are trainable, and $\phi_h$ is the $\tanh$ function. The scaling factor
\begin{equation}
    G_k=\gamma\left\|\bm{r}_{t+1}^{(k)}\right\|^2+\kappa\,G_{k-1},
    \qquad G_0=0,
    \label{eq:gk}
\end{equation}
is inspired by RMSprop \cite{tieleman2012}. The residual gives the direction of the update, and $G_k$ controls its size. The constants are $\gamma=0.1$ and $\kappa=0.9$ \cite{nagoor2017}, and a small $\epsilon>0$ prevents division by zero. The state after the last layer, $\bm{y}_{t+1}=\bm{y}_{t+1}^{(K)}$, is the prediction for the new time step and the input of the next one. The same parameters are used in all time steps.

\textbf{Newton initialization.} For small arguments, the $\tanh$ function is close to the identity, and the first layer is a linear correction of the residual. The exact Newton correction would use the matrix $(\bm{I}+\Delta t\,\bm{J})^{-1}$, where $\bm{J}=\partial\bm{f}/\partial\bm{y}$ is the Jacobian of the reduced transport term. We therefore initialize
\begin{equation}
    \bm{U}=\left(\bm{I}+\Delta t\,\bm{J}_0\right)^{-1},
    \qquad \bm{w}=\bm{1}.
    \label{eq:newton_init}
\end{equation}
The Jacobian at the initial saturation is not suitable for a waterflood, because water is immobile at $S_w=S_{wir}$ and $\bm{J}$ vanishes there. Instead, $\bm{J}_0$ is the mean Jacobian over a sample of states from the training simulations. The network then starts as an approximate implicit solver, and training only has to refine it.

\textbf{Training.} The training targets are the projections of the FOM saturations on the basis, $\bm{y}_t^{\mathrm{FOM}}=\bm{P}_s^T(\bm{S}_t^{\mathrm{FOM}}-\bar{\bm{S}})$. The parameters minimize the mean squared error between the predicted and the target coefficients over all training reservoirs and time steps. Training has two stages. In the first stage, each time step starts from the exact projected state. In the second stage, the network predicts complete simulations from the initial state, with a horizon that grows during training, so that it learns to limit the accumulation of its own errors. The flux system~\eqref{eq:flux_system} is part of this computation, and the gradients pass through it.

Because the targets come from the FOM, and not from the reduced equation, the trained network does more than imitate Newton's method. It also learns to correct part of the POD and DEIM error. This is the main reason for using a network in the transport step.

\subsection{Overall Computational Workflow}
\label{subsec:workflow}

The complete procedure for a given reservoir is:
\begin{enumerate}[label=(\arabic*)]
    \item Compute the K--L modes of the prior and choose the number of modes $n$.
    \item Draw random reservoirs from the prior and run the FOM for each of them. Divide the simulations into training, validation and test sets.
    \item Compute the POD bases of the rates and the saturation from the training set, the DEIM basis, and the selected gridblocks and faces. Add a pressure basis if the BHP is an observation.
    \item Initialize the DR-RNN with the Newton matrix and train it in two stages. Estimate $\bm{\mu}_T$ and $\bm{C}_T$ from reservoirs that are not used for training.
    \item For each of the $N_e$ ensemble members, draw $\bm{c}_{\mathrm{uc},\ell}$, $\bm{m}^{\perp}_\ell$ and the perturbed data, and solve the RML problem~\eqref{eq:rml_objective} with the reduced model.
    \item Use the accepted reservoirs to compute the estimate, its uncertainty and the production forecast. Repeat a small number of the simulations with the FOM to confirm the match.
\end{enumerate}
The first four steps are carried out once. All simulations inside the RML optimization use the reduced model, and the gradients are obtained by automatic differentiation.

\section{Numerical Results and Discussion}
\label{sec:results}

This section tests the framework on two waterflooding problems. \Cref{tab:overview} gives an overview. The unknown fields, the number of gridblocks, the well control and the length of the history change from one problem to the next, whereas the method remains the same. For each problem, we describe the numerical setup, the configuration of the reduced model and of RML, and the results. The section ends with a discussion of both problems.

\begin{table}[!htbp]
\centering
\small
\caption{Overview of the two test problems.}
\label{tab:overview}
\begin{tabular}{lcc}
\toprule
 & Test Problem 1 & Test Problem 2 \\
\midrule
Reservoir & Two-dimensional \cite{wuthesis1999} & Two-dimensional \cite{emerick2012} \\
Active gridblocks $N$ & 625 & 3,600 \\
Injectors / producers & 1 / 4 & 2 / 5 \\
Unknown fields & Permeability, porosity & Permeability \\
Number of unknowns $N_m$ & 1,250 & 3,600 \\
Number of data $N_d$ & 152 & 312 \\
Well control & Prescribed rates & Prescribed BHP \\
History; forecast (days) & 380; 380 & 3,900; 1,950 \\
\bottomrule
\end{tabular}
\end{table}

\subsection{Evaluation Metrics}
\label{subsec:metrics}

The accuracy of the reduced model is measured on test reservoirs that are not used for training. The relative saturation error of one reservoir is
\begin{equation}
    \varepsilon_S=
    \left(\frac{\sum_t\|\widehat{\bm{S}}_t-\bm{S}_t\|_2^2}{\sum_t\|\bm{S}_t-\bm{S}_0\|_2^2}\right)^{1/2},
    \label{eq:eps_s}
\end{equation}
where $\bm{S}_0$ is the initial saturation. It is compared with the projection error, which is obtained when $\widehat{\bm{S}}_t$ in \cref{eq:eps_s} is the projection of the FOM solution on the basis,
\begin{equation}
    \widehat{\bm{S}}_t^{\mathrm{proj}}=\bar{\bm{S}}+\bm{P}_s\bm{P}_s^T\left(\bm{S}_t-\bar{\bm{S}}\right).
    \label{eq:projection}
\end{equation}
No model that uses the basis $\bm{P}_s$ can have a smaller error in any time step. The error of the well responses is expressed relative to the measurement noise,
\begin{equation}
    \varepsilon_d=
    \left[\frac{1}{N_d}\sum_{j=1}^{N_d}\left(\frac{\widehat{d}_j-d_j}{\sigma_j}\right)^2\right]^{1/2},
    \label{eq:eps_d}
\end{equation}
where $\sigma_j$ is the standard deviation of the noise. A value below one means that the surrogate is more accurate than the data.

The result of the inversion is measured with three quantities. The data mismatch is $\varepsilon_d$ computed between the predictions of the matched reservoirs and the observations; it should be close to one. The coefficient of determination of the estimated field is
\begin{equation}
    R^2=1-\frac{\|\bm{m}_{\mathrm{true}}-\widehat{\bm{m}}\|_2^2}{\|\bm{m}_{\mathrm{true}}-\overline{m}_{\mathrm{true}}\|_2^2},
    \label{eq:r2}
\end{equation}
where $\widehat{\bm{m}}$ is the ensemble mean and $\overline{m}_{\mathrm{true}}$ is the spatial mean of the true field. The forecast is measured for the water fraction of the producers in Test Problem 1, and for the total oil rate and the total water rate of all producers in Test Problem 2. We report the mean absolute error of the ensemble median, the mean width of the band between the 10th and 90th percentiles of the ensemble, and the coverage, that is, the fraction of the true values inside this band. In Test Problem 2, the error and the width are divided by the mean of the true rate in the forecast period. The speed-up is the ratio of the run times of the FOM and the reduced model for the same reservoir and on the same computer.

\subsection{Test Problem 1: Joint Estimation of Permeability and Porosity}
\label{subsec:tp1}

\subsubsection{Numerical Setup}

The first problem is based on the heterogeneous reservoir of Wu \cite{wuthesis1999,wu1999}. One injector in the centre of a square reservoir displaces oil towards four producers. Both the permeability and the porosity of all 625 gridblocks are unknown. The log-permeability and the porosity are Gaussian fields with the same spherical covariance function and a cross-correlation of 0.5. \Cref{tab:tp1} lists the parameters. The published production rates do not balance the injection rate. Since the fluids are incompressible in our model, we increased the rate of each producer from 250 to 312.5 bbl/day. The noise levels are assumptions of this study. The synthetic data come from one further random reservoir, which is called the true reservoir and is used neither for training nor for the estimation of the surrogate error.

\begin{table}[!htbp]
\centering
\small
\caption{Test Problem 1: reservoir and data. Values marked with $\dagger$ are chosen in this study.}
\label{tab:tp1}
\begin{tabular}{ll}
\toprule
Quantity & Value \\
\midrule
Grid & $25\times25\times1$ gridblocks of $44\times44\times30$ ft \\
Injector & Gridblock (13,\,13), 1,250 bbl/day \\
Producers & (6,\,6), (6,\,20), (20,\,6), (20,\,20), 312.5 bbl/day each$^\dagger$ \\
Initial pressure & 4,000 psi \\
$S_{wir}$; $S_{or}$ & 0.16; 0.20 \\
Viscosity of oil; water & 0.82 cP; 1.0 cP \\
Corey exponents; endpoints & 2; 1$^\dagger$ \\
Log-permeability (mD) & Mean 4.0, variance 0.5 \\
Porosity & Mean 0.25, variance 0.0025 \\
Correlation ranges & 360 ft and 600 ft \\
History; forecast; time step & 380 days; 380 days$^\dagger$; 10 days$^\dagger$ \\
Data & BHP and water--oil ratio of each producer, every 20 days$^\dagger$ \\
Noise & 10 psi; 10\% of the ratio, at least 0.05$^\dagger$ \\
\bottomrule
\end{tabular}
\end{table}

\subsubsection{DR-RNN Setup}

The reduced model is built from 200 training simulations of 760 days, so that the bases and the network cover the history and the forecast. The saved time steps give 15,200 snapshots. Another 20 simulations are used for validation and 20 for testing. In a first test with only 20 training simulations, the saturation error in the forecast period was 7\% for the training reservoirs but more than 20\% for new reservoirs, which showed that this number was too small. The reduced model has $r_q=40$ flux modes, $r_s=40$ saturation modes and $d_s=80$ DEIM points, and the pressure is recovered with 40 modes. All models use the time step of the FOM.

The DR-RNN has $K=10$ layers and 1,649 trainable parameters. The Adam optimizer is applied for 300 iterations on single time steps, with a learning rate of $10^{-3}$, and for 800 iterations on complete simulations, with a learning rate that decreases from $2\times10^{-3}$ to $10^{-4}$. Each iteration uses 48 time steps in the first stage and 16 reservoirs in the second. The parameters with the smallest validation error are kept. The step sizes $\eta_k$ start from 0.05.

\subsubsection{RML Setup}

The K--L expansion has $n=179$ modes, which represent 90\% of the prior variance of the two fields. We did not study the influence of this number. RML is applied with $N_e=500$ ensemble members and at most 40 L-BFGS iterations. The statistics of the surrogate error, $\bm{\mu}_T$ and $\bm{C}_T$, are estimated from the 40 validation and test reservoirs. The predicted water fraction is limited to 0.95 in the inversion, so that the water--oil ratio remains finite if the reduced model overestimates the saturation.

This reservoir is small enough for RML with the FOM. We therefore repeat the inversion of the first 50 members with the FOM and $\bm{C}_D$ only, using the same prior draws and the same random numbers for the data perturbation. A second set of 50 members uses the DR-RNN without $\bm{\mu}_T$ and $\bm{C}_T$. It shows the effect of the surrogate error in the likelihood.

\subsubsection{Results}

\begin{figure}[!htbp]
\centering
\includegraphics[width=0.95\linewidth]{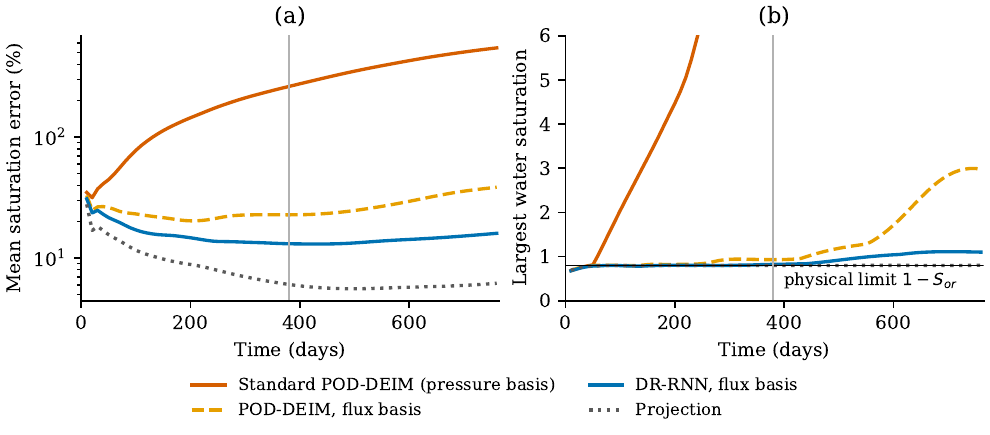}
\caption{Test Problem 1: comparison of the reduced models. (a) Relative saturation error at each time, averaged over the 20 test reservoirs, on a logarithmic axis. (b) Largest water saturation in all gridblocks and test reservoirs; the curve of the standard model leaves the plotted range. The vertical line marks the end of the history.}
\label{fig:tp1_stability}
\end{figure}

\textbf{Accuracy of the reduced model.} \Cref{fig:tp1_stability} compares the reduced models for the 20 test reservoirs. They use the same saturation basis and the same DEIM points. The first is a standard POD--DEIM model, in which the pressure is reduced with 40 modes and the transport equation is solved with Newton's method. It is unstable. Its mean saturation error over the 760 days is 376\%, and the computed saturations lie between $-27$ and $29$, although the physical range is 0.16 to 0.80. Newton's method converges in every time step, so the reduced equations themselves are the cause. The second model uses the flux basis of Section~\ref{subsubsec:flux}, which conserves fluid in every gridblock. The mean error decreases to 29\%, but it grows in the forecast period, and the largest saturation reaches 3.0. In the third model, the DR-RNN replaces Newton's method. The mean error is 14.5\%, it remains nearly constant in time, and the saturations stay between $-0.08$ and $1.11$. The violation of the physical range is much smaller but not zero. The projection error of the basis is 6.7\%.

The DR-RNN is more accurate than the converged Newton solution of the same reduced equation. This confirms that the training corrects a part of the reduction error. The main source of this error is DEIM. Without DEIM, that is, when the water flow is evaluated in all gridblocks, the mean error of Newton's method is 14\% with the pressure basis and 9\% with the flux basis. The strong instability of the standard model therefore results from the combination of the pressure-based flux and DEIM. The DR-RNN reaches a similar accuracy as the pressure-based model without DEIM, but it evaluates the water flow in only 80 of the 625 gridblocks. In preliminary tests, networks with six and ten layers had almost the same error, so the depth of the network is not the limiting factor.

The errors of the well responses are larger than the noise. Over the 40 validation and test reservoirs, the root-mean-square error is 2.1 times the noise for the BHP and 4.9 times the noise for the water--oil ratio. A few wells with a large error dominate these values. This is why the error of the surrogate is included in the inversion.

\begin{figure}[!htbp]
\centering
\includegraphics[width=\linewidth]{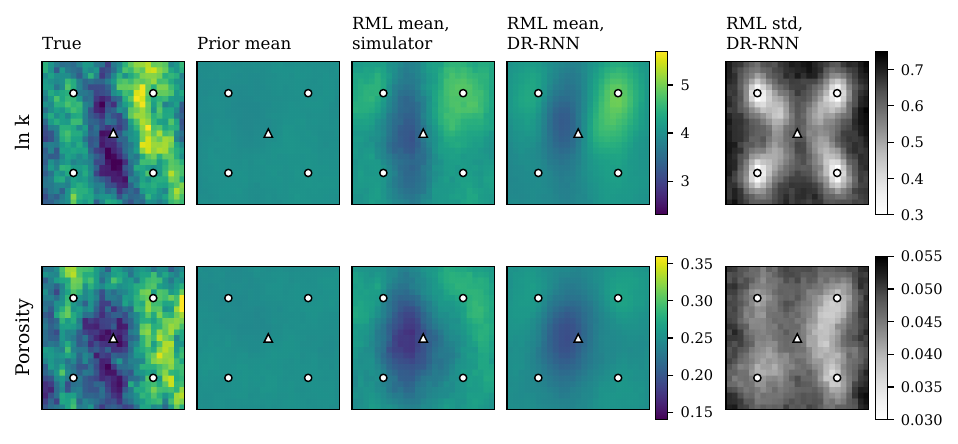}
\caption{Test Problem 1: log-permeability (top) and porosity (bottom). From left to right: true field, prior mean, RML mean with the FOM (50 members), RML mean with the DR-RNN (500 members), and standard deviation of the ensemble obtained with the DR-RNN. The triangle marks the injector and the circles mark the producers.}
\label{fig:tp1_fields}
\end{figure}

\textbf{History match.} All 500 members obtained with the DR-RNN and all 50 members obtained with the FOM satisfy the acceptance criterion. \Cref{fig:tp1_fields} compares the estimated fields. The prior mean contains no information about the position of the heterogeneities. The two estimates find the same main features: a zone of low permeability and low porosity around the injector, and a zone of high permeability near the upper right producer. For the 50 members computed with both models, the correlation between the mean updates of the fields is 0.94 for the log-permeability and 0.96 for the porosity; for single members, it is 0.83 on average for both fields. The estimates are smoother than the true fields, and $R^2$ is about 0.4 even with the FOM. The data of four producers cannot determine the small-scale variations. In addition, a late water breakthrough can be explained by a high porosity or by a low permeability along the flow path, so the data separate the two fields only partly. The standard deviation is smallest near the producers and along the paths between the injector and the producers, where the data contain the most information.

\begin{figure}[!htbp]
\centering
\includegraphics[width=\linewidth]{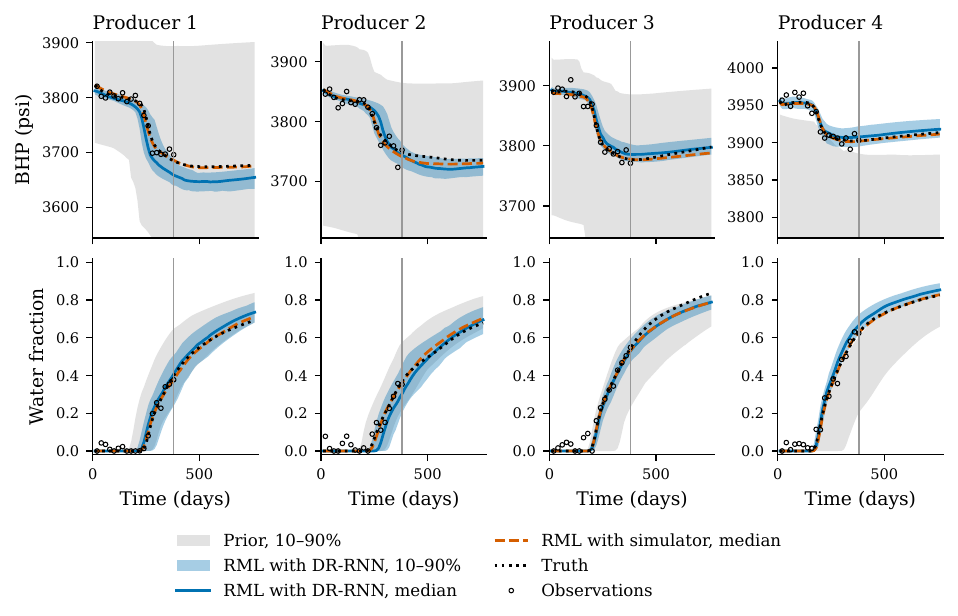}
\caption{Test Problem 1: BHP (top) and water fraction (bottom) of the four producers. The vertical line marks the end of the history. The bands show the 10th to 90th percentiles of the prior and of the first 50 members matched with the DR-RNN. All reservoirs, also those matched with the DR-RNN, are simulated with the FOM. The observed water fractions are computed from the observed water--oil ratios. The BHP axis does not show the complete range of the prior.}
\label{fig:tp1_wells}
\end{figure}

\Cref{fig:tp1_wells} shows the BHP and the water fraction of the four producers. The matched ensembles follow the observations and are much narrower than the prior. In the forecast period, the median of the FOM ensemble stays close to the truth. The median of the DR-RNN ensemble shows larger deviations. For example, the BHP of Producer 1 is too low, and the water arrives somewhat too late at Producer 2.

\Cref{tab:tp1_results} compares the first 50 members of each ensemble. All matched reservoirs of the table are simulated with the FOM, so that the values do not contain the prediction error of the DR-RNN. The mismatch decreases from 11 for the prior to 2.2 with the DR-RNN, whereas RML with the FOM reaches the noise level. This difference is the price of the surrogate. The forecast band is also wider with the DR-RNN, 0.13 instead of 0.06. A part of this increase is intended, because the likelihood contains the surrogate error. When this error is ignored, the mismatch is smaller and the band is narrower, and the band still covers the truth. The surrogate happens to be more accurate for the true reservoir than on average, in particular for the BHP, where its error is 0.4 times the noise compared with 2.1 for the 40 reservoirs used to estimate $\bm{C}_T$. This result for a single reservoir therefore does not justify neglecting the surrogate error in general, since its size for the true reservoir is unknown in practice.

\begin{table}[!htbp]
\centering
\small
\caption{Test Problem 1: results for the first 50 ensemble members. The mismatch is the median over the members. The mismatch and the forecast of the water fraction are computed with the FOM for all matched reservoirs. The mean prior fields are computed from 500 members.}
\label{tab:tp1_results}
\begin{tabular}{lcccccc}
\toprule
 & & \multicolumn{2}{c}{$R^2$} & \multicolumn{3}{c}{Forecast of the water fraction} \\
\cmidrule(lr){3-4}\cmidrule(lr){5-7}
 & Mismatch & $\ln k$ & $\phi$ & Error & Band width & Coverage \\
\midrule
Prior & 11.1 & 0.04 & 0.00 & 0.095 & 0.26 & 0.84 \\
RML with the FOM & 1.0 & 0.40 & 0.41 & 0.018 & 0.06 & 0.72 \\
RML with the DR-RNN & 2.2 & 0.38 & 0.36 & 0.028 & 0.13 & 0.91 \\
RML with the DR-RNN, without $\bm{C}_T$ & 1.5 & 0.41 & 0.38 & 0.029 & 0.10 & 0.93 \\
\bottomrule
\end{tabular}
\end{table}

\textbf{Computing time.} On one processor core, one RML member takes about 2.4 s with the DR-RNN and 15 s with the FOM. The 500 members with the DR-RNN need about 20 minutes, and the training needs about 36 minutes. The FOM would need about two hours for 500 members. The total saving is thus only about a factor of two for this small reservoir, because the FOM itself is fast.

\FloatBarrier

\subsection{Test Problem 2: Permeability from a Long Production History}
\label{subsec:tp2}

\subsubsection{Numerical Setup}

The second problem follows the waterflooding example of Emerick \cite{emerick2012}. The reservoir has $60\times60$ gridblocks, two injectors and five producers, and only the permeability is unknown. All wells operate at a prescribed BHP. Their rates are therefore unknown, and they are obtained directly from the reduced rate vector $\widehat{\bm{q}}$. The prior covariance function is exponential and anisotropic,
\begin{equation}
    C(\Delta x',\Delta y')=\sigma_k^2\exp\left[-\sqrt{(\Delta x'/L_1)^2+(\Delta y'/L_2)^2}\right],
    \label{eq:tp2_cov}
\end{equation}
where $\Delta x'$ and $\Delta y'$ are the distances along and across the main direction of correlation. \Cref{tab:tp2} lists the parameters. The original description does not give the well positions and the fluid properties in the text. We read the positions from the published maps and chose the missing properties. The original model is slightly compressible, whereas our model is incompressible. The results can therefore not be compared directly with those of \cite{emerick2012}. The time step of 50 days was checked with a step of 10 days. The differences were about 2\% for the saturation and 2--3\% for the rates, which is smaller than the noise.

The noise is 5\% of the rate, but not less than 20 bbl/day, since a well without water would otherwise have data without any error. Negative noisy rates are set to zero. The true reservoir is a further random sample of the prior and is not used for training. During its history, water arrives only at Producer 5.

\begin{table}[!htbp]
\centering
\small
\caption{Test Problem 2: reservoir and data. Values marked with $\dagger$ are chosen in this study, and the well positions are read from the maps in \cite{emerick2012}.}
\label{tab:tp2}
\begin{tabular}{ll}
\toprule
Quantity & Value \\
\midrule
Grid & $60\times60\times1$ gridblocks of $150\times150\times25$ ft \\
Injectors I1, I2 & (31,\,33), (35,\,3), BHP 3,000 psi \\
Producers P1--P5 & (8,\,53), (51,\,56), (7,\,34), (15,\,11), (53,\,29), BHP 1,000 psi \\
Well radius & 0.3 ft$^\dagger$ \\
Porosity & 0.25 \\
$S_{wir}$; $S_{or}$ & 0.20; 0.20$^\dagger$ \\
Viscosity of oil; water & 2.0 cP; 1.0 cP$^\dagger$ \\
Corey exponents; endpoints & 2; 1$^\dagger$ \\
Log-permeability (mD) & Mean 5, variance $\sigma_k^2=1$ \\
Correlation lengths; direction & $L_1=3{,}750$ ft, $L_2=1{,}050$ ft; $45^\circ$ \\
History; forecast; time step & 3,900 days; 1,950 days$^\dagger$; 50 days$^\dagger$ \\
Data & Oil and water rates, water injection rates, every 150 days \\
Noise & 5\% of the rate, at least 20 bbl/day$^\dagger$ \\
\bottomrule
\end{tabular}
\end{table}

\subsubsection{DR-RNN Setup}

The network has the same structure as in Test Problem 1, with $K=10$ layers and 1,649 trainable parameters. The training procedure is also the same. The bases and the network are built from 200 simulations of 5,850 days, which cover the history and the forecast. Another 20 simulations are used for validation and 20 for testing. The reduced model has $r_q=40$ flux modes, $r_s=40$ saturation modes and $d_s=160$ DEIM points. The flux system is computed from the 630 sampled faces (Section~\ref{subsubsec:flux}), which did not change the accuracy. In total, the model evaluates 1,555 of the 3,600 gridblocks.

A larger model with 80 saturation modes and 320 DEIM points was also trained. Its test error was only slightly smaller, 22\% instead of 25\%, and it was twice as expensive. We therefore use the smaller model.

\subsubsection{RML Setup}

The K--L expansion has $n=175$ modes, which represent 90\% of the prior variance. RML is applied with $N_e=500$ members and the settings of Test Problem 1. The first 20 members are also matched with the FOM, using the same random numbers and $\bm{C}_D$ only. A further set of 50 members uses the DR-RNN without $\bm{\mu}_T$ and $\bm{C}_T$.

The statistics of the surrogate error need more care than in Test Problem 1. The wells are controlled by BHP, so the rates differ strongly from one reservoir to the next, and the error in bbl/day grows with the rate. In a first attempt, we used the absolute error, as in Test Problem 1. The reservoirs with high rates then dominated the statistics, the standard deviations of $\bm{C}_T$ were 8 to 16 times the noise, and the data had almost no influence. We therefore divide the error of each of the 40 validation and test reservoirs by its own noise level before we compute $\bm{\mu}_T$ and $\bm{C}_T$, and multiply the result by the noise level of the observed data. All results below use this relative error.

\subsubsection{Results}

\begin{figure}[!htbp]
\centering
\includegraphics[width=\linewidth]{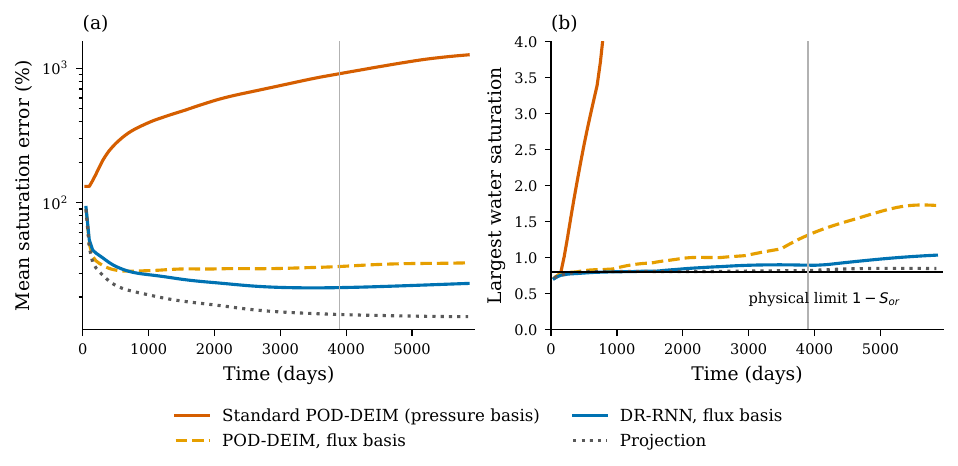}
\caption{Test Problem 2: comparison of the reduced models. (a) Relative saturation error at each time, averaged over the 20 test reservoirs, on a logarithmic axis. (b) Largest water saturation in all gridblocks and test reservoirs; the curve of the standard model leaves the plotted range. The vertical line marks the end of the history.}
\label{fig:tp2_stability}
\end{figure}

\textbf{Accuracy of the reduced model.} \Cref{fig:tp2_stability} compares the reduced models for the 20 test reservoirs over 5,850 days. The standard POD--DEIM model with 40 pressure modes is again unstable. Its mean saturation error is 946\%, and the saturations lie between $-51$ and $51$. The flux basis reduces the mean error to 34\%, but the saturations still reach $-1.3$ and $1.7$. With the DR-RNN, the mean error is 25\%, the largest error of a single reservoir decreases from 70\% to 37\%, and the saturations stay between $-0.05$ and $1.04$. The error changes little in the forecast period: it is 25\% in the history and 24\% in the forecast. The projection error is 16\%, more than twice the value of Test Problem 1, because the fronts have very different shapes and speeds in the different reservoirs.

Without DEIM, Newton's method with the flux basis gives a mean error of 23\%. The DR-RNN thus removes most of the DEIM error, and the remaining error comes mainly from the small number of modes. The error of the well responses of the 40 validation and test reservoirs is 3.0 times the noise for the oil and water rates and 2.0 times the noise for the injection rates.

\begin{figure}[!htbp]
\centering
\includegraphics[width=\linewidth]{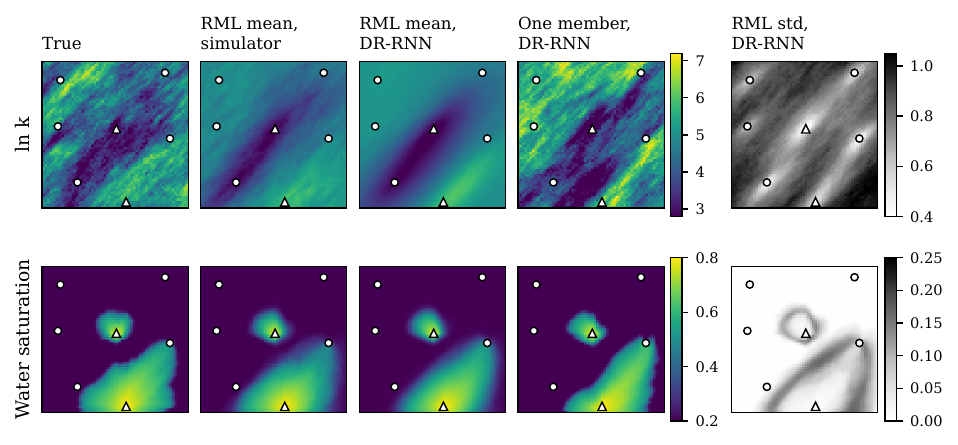}
\caption{Test Problem 2: log-permeability (top) and water saturation at the end of the history (bottom). From left to right: true field, RML mean with the FOM (17 members), RML mean with the DR-RNN, one member obtained with the DR-RNN, and standard deviation of the ensemble obtained with the DR-RNN. The log-permeability uses 500 members of the DR-RNN. The saturations are computed with the FOM, for the first 50 of these members. Triangles mark the injectors I1 (centre) and I2, and circles mark the producers.}
\label{fig:tp2_fields}
\end{figure}

\textbf{History match.} All 500 members obtained with the DR-RNN satisfy the acceptance criterion. With the FOM, 17 of 20 members are accepted; in the other three, the optimization stopped at a much larger objective value. \Cref{fig:tp2_fields} compares the estimated fields. Both estimates find the zone of low permeability that extends from Producer 4 through Injector 1 towards Producer 2, and the better zone near Injector 2. For the 17 members accepted in both ensembles, the correlation between the mean updates of the log-permeability is 0.96, and it is 0.95 on average for single members. A single member contains the small-scale variations of the prior, which the mean does not show. The standard deviation is smallest along the main direction of correlation through the wells. The estimated water saturation at the end of the history also agrees with the truth in its main features. The root-mean-square error of the mean saturation is 0.039 with the FOM and 0.044 with the DR-RNN.

\begin{figure}[!htbp]
\centering
\includegraphics[width=\linewidth]{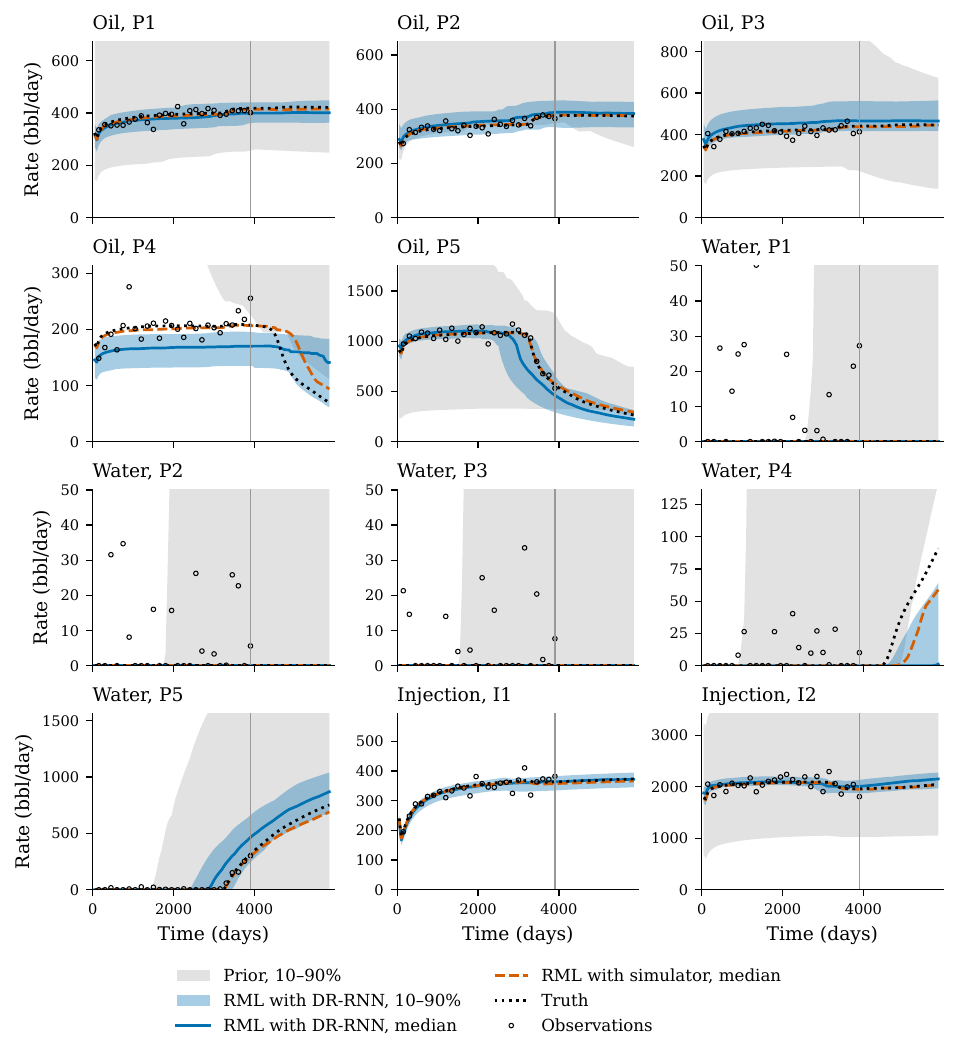}
\caption{Test Problem 2: oil and water rates of the five producers and rates of the two injectors. The vertical line marks the end of the history. The bands show the 10th to 90th percentiles of the prior and of the first 50 members matched with the DR-RNN. All reservoirs are simulated with the FOM. The true water rates of P1--P3 are zero, and the positive observations are noise. The axes do not show the complete range of the prior.}
\label{fig:tp2_wells}
\end{figure}

\Cref{fig:tp2_wells} shows the well rates, and \Cref{tab:tp2_results} summarizes the results. All matched reservoirs are simulated with the FOM. The mismatch decreases from 50 for the prior to 2.2 with the DR-RNN, compared with 0.9 with the FOM. The prior forecasts of the total rates are very uncertain, and their median is far from the truth. The matched ensembles are much closer. The median error of the total oil rate in the forecast is 3\% with the DR-RNN and 1\% with the FOM. For the total water rate, it is 16\% and 8\%. The forecast band of the DR-RNN is wider, and it contains the true total rates at all times. For Producer 5, the median of the DR-RNN ensemble predicts the water somewhat too early. At Producer 4, the water arrives only in the forecast period, after about 4,500 days, so the history contains no direct information about it. The FOM ensemble predicts this breakthrough several hundred days too late, and about half of the DR-RNN members predict almost no water at this well until the end of the forecast.

\begin{table}[!htbp]
\centering
\small
\caption{Test Problem 2: results of the history match. The mismatch is the median over the members. The mismatch and the forecast are computed with the FOM for 50 prior reservoirs, the 17 accepted members of the FOM, and 50 members of each DR-RNN ensemble. The value of $R^2$ uses all accepted members, and 500 members for the prior. Error and band width are given in per cent of the mean true rate.}
\label{tab:tp2_results}
\setlength{\tabcolsep}{4pt}
\begin{tabular}{lcccccccc}
\toprule
 & & & \multicolumn{3}{c}{Total oil rate} & \multicolumn{3}{c}{Total water rate} \\
\cmidrule(lr){4-6}\cmidrule(lr){7-9}
 & Mismatch & $R^2$ & Error & Width & Coverage & Error & Width & Coverage \\
\midrule
Prior & 49.9 & $-0.28$ & 51 & 47 & 0.00 & 399 & 1406 & 1.00 \\
RML, FOM & 0.9 & 0.46 & 1 & 10 & 1.00 & 8 & 23 & 1.00 \\
RML, DR-RNN & 2.2 & 0.45 & 3 & 18 & 1.00 & 16 & 63 & 1.00 \\
DR-RNN, no $\bm{C}_T$ & 3.0 & 0.46 & 7 & 12 & 0.36 & 40 & 48 & 0.00 \\
\bottomrule
\end{tabular}
\end{table}

\textbf{Effect of the surrogate error.} When $\bm{\mu}_T$ and $\bm{C}_T$ are ignored, the value of $R^2$ hardly changes, but the mismatch increases from 2.2 to 3.0. The error of the oil forecast grows from 3\% to 7\%, and that of the water forecast from 16\% to 40\%. At the same time, the bands become narrower. The band of the oil rate contains only 36\% of the true values, and the band of the water rate contains none. The reservoirs then fit the error of the surrogate, and the forecast is both wrong and too confident. This result supports the use of the surrogate error in the likelihood.

\textbf{Computing time.} On one processor core, the FOM needs 2.7 s for one reservoir and the DR-RNN 0.06 s, if 20 reservoirs are computed together. This is a speed-up of about 40. One RML member takes 3.5 s with the DR-RNN and 54 s with the FOM, which is a speed-up of about 15. It is smaller because the gradient calculation and the optimizer add their own cost. The 500 members with the DR-RNN need about 30 minutes, the training about 49 minutes, and the simulations for training, validation and testing about 11 minutes. The FOM would need about 7.5 hours for 500 members. The complete study is thus about five times faster with the DR-RNN.

\FloatBarrier

\subsection{Discussion}

The two problems lead to similar conclusions. The flux basis removes the strong instability of the standard POD--DEIM model, and the DR-RNN reduces the error further with the same modes and DEIM points. The matched reservoirs are less sensitive to the remaining error than the saturation error suggests, because the well data mainly determine the large-scale features, which the reduced model represents well.

The surrogate error should be included in the likelihood. Neglecting it did no harm in the first problem but gave an overconfident forecast in the second, and its size for the true reservoir is not known in advance. Since the training cost does not depend on the number of ensemble members, the approach is most useful for large ensembles.

The present study is limited to two-dimensional reservoirs with fixed well positions, with one reference reservoir for each problem, and to the period covered by the training simulations. Channelized reservoirs would require a different parameterization \cite{sarma2008,vo2014}.

\section{Conclusions}
\label{sec:conclusions}

We have presented a framework for Bayesian history matching in which a physics-embedded DR-RNN replaces the reservoir simulator inside RML. The reduced model combines a flux basis that conserves the fluid volume in every gridblock with a DR-RNN that advances the water saturation, and its error is included in the likelihood.

In both waterflooding problems, the DR-RNN gave stable predictions over the history and the forecast, whereas the standard POD--DEIM model was unstable. Its accuracy was sufficient for history matching: the mean updates of the property fields had correlations of 0.94 to 0.96 with those of the full-order simulator, at about one sixth and one fifteenth of the computing time per ensemble member. The match was less exact, however, and the forecast was more uncertain. The results also show that the error of the reduced model should be part of the inversion. In the second problem, neglecting it led to a forecast that was confident but wrong.

These results indicate that the DR-RNN is a practical surrogate for ensemble-based history matching, in particular when many ensemble members are required. Future work will aim at a more accurate network, in which the remaining reduction error is learned explicitly, and at three-dimensional reservoirs with more complex geology.


\end{document}